\documentclass[aps,prl,reprint]{revtex4-2}

\usepackage{bbm, amsthm, bm, textcomp, nicefrac, geometry,ragged2e}
\usepackage[dvipsnames]{xcolor}
\usepackage[bbgreekl]{mathbbol}
\usepackage{graphicx,epstopdf,color,verbatim,enumitem}
\usepackage{pbox,array}
\usepackage{mathrsfs}
\usepackage{amssymb}
\usepackage{textgreek}
\usepackage{mathtools}
\usepackage{stackrel}
\usepackage[thinlines]{easytable}
\usepackage{amsmath}

\usepackage{booktabs}
\usepackage[utf8]{inputenc}
\makeatletter

\usepackage{soul}
\usepackage[caption=false]{subfig}
\usepackage{hyperref}
\hypersetup{
    colorlinks = true,
    linkcolor = teal,
    citecolor = teal,
    filecolor = teal,      
    urlcolor = teal,
}

\usepackage[T1]{fontenc}
\usepackage[caption=false]{subfig}
\usepackage{babel}
\usepackage[linesnumbered,ruled]{algorithm2e}
\usepackage[normalem]{ulem}

\def\BibTeX{{\rm B\kern-.05em{\sc i\kern-.025em b}\kern-.08em
    T\kern-.1667em\lower.7ex\hbox{E}\kern-.125emX}}
  
\newcommand{\ket}[1]{\left|#1\right\rangle}

\definecolor{brickred}{rgb}{0.8, 0.0, 0.0}

\begin{document}

\preprint{APS/123-QED}
\title{Quantum Networks beyond Graph States}

\author{Alexander Pirker$^{*,\dagger}$}

\affiliation{$^{*}$Universit\"at Innsbruck, Institut f\"ur Theoretische Physik, Technikerstra{\ss}e 21a, Innsbruck 6020, Austria\\ $^{\dagger}$Quantum Network Design GmbH, Technikerstraße 21a, 6020 Innsbruck, Austria}

\date{\today}

\begin{abstract}
We present a protocol to distribute any quantum state in a quantum network. First, we identify requests to distribute a quantum state with a quantum circuit acting on a known, fixed, input state. Next, we divide the circuit into Clifford and Non-Clifford parts. We associate each sub-circuit with entangled states by using results from measurement-based quantum computing. As a consequence, preparing a quantum state in a network corresponds to executing a distributed circuit via MBQC by consuming entanglement in the network. Using our results we find that graph states suffice to distribute any quantum state, motivating entanglement-based quantum networks based on graph states. For such networks the maximum storage of each node scales linear in the number of nodes of the network. As an application we study distributed quantum computing (DQC), and find that the overall storage in the network scales quadratically in the number of nodes and linear in the nesting-depth of Clifford operations.
\end{abstract}

\maketitle

\paragraph{Introduction.---} Quantum networks form the cornerstone for many of promising applications of quantum information. These applications range from quantum key distribution \cite{LoQKD,GottesmanQKD} over sensing \cite{Sekatski2020,Hamann_2025} to distributed quantum computing (DQC) \cite{Beals20120686,CiracDistributed}. For DQC, most recent works focus on remote gates in terms of CNOTs. Ref. \cite{Stack2026} investigates fault-tolerant, transversal CNOT gates whereas \cite{Gupta_2026} investigates DQC via CNOT gates between super-conducting qubits. DQC via satellites with remote CNOT gates was studied in \cite{czerwinski2026}, and between photonic chips in \cite{Feng2025}. Ref. \cite{Xue2026} studies graph partitioning algorithms for resource distribution across QPUs for measurement-based quantum computing (MBQC). In \cite{Bandini2026} the authors propose a greedy algorithm to minimize the amount of Bell-pairs used in DQC. The distribution of GHZ states in a network of Bell-states was studied in \cite{Chelluri2026}. Other works investigate multipartite resources for DQC, such as \cite{vanMontfort2025} for how to construct fault-tolerant MBQC architectures using 3D cluster state like structures. How to assign qubits of graph states to different QPUs for distributed quantum computing was subject of \cite{Fredrik_Pettersen_2026}. In contrast, Ref. \cite{Loke2026} investigates the use of GHZ states instead of Bell-states for fan-outs. In summary, a network of QPUs for DQC requires entanglement, either in terms of Bell-states or multipartite states such as graph states. This is the one of the main purposes of future quantum networks.

Sharing entanglement goes beyond what classical network can do, and hence it is considered one key goal for future quantum networks. To build entangled states in a network, two approaches were studied: Bottom-up (on-demand) and top-down (entanglement-based). In bottom-up networks the devices of the network fuse short-distance entangled states, distributed on-demand and depending on the request, to build a larger entangled state \cite{Campbell2007,Cuquet2012,Benjamin2006}. We note that the devices perform these actions upon request arrival, and the target state grows from the fusing operations. Contrarily, in top-down networks the nodes of the network pre-distribute shared entanglement, referred to as network state, before any request and consume it upon a request \cite{Pirker_2018,Pirker_2019} to construct the requested entangled state. To that end the nodes of the network perform measurements and other operations on the network state to generate the requested state. Historically, repeater networks, a sub-class of bottom-up networks, have received a lot of attention \cite{1GRepeater,Munro2008,Das2018}, with the goal of generating Bell-states between two nodes. Fewer works were studying the distribution of multipartite states in networks, such as graph states \cite{He04,Meignant_2019,Freund2025}, and even less works go beyond them, such as W-states \cite{chatterjee2025,Ramiro2025_W} or Dickie-states \cite{Roga2023}.

Here we present a protocol for entanglement-based quantum networks (EBQN) which goes beyond the generation of graph states. We note that preparing a state in a network can be formulated as a quantum circuit transforming a known input state. Operations in such a circuit correspond to either Clifford operations or Non-Clifford operations.  To execute the circuit in a distributed way we associate with each of the operations one or several entangled states. For Clifford operations we point out that we can compress all consecutive Clifford operations into a single entangled states of minimal size. This enables the network to execute the circuit via MBQC, and thereby prepare the requested state. Our scheme solely requires Bell-states and GHZ-states. As a consequence, a quantum network sharing such states consumes them upon request after finding a circuit to prepare the desired state. The number of overall required qubits in the network for our scheme scale quadratically in the number of nodes, and linearly in the nesting depth of Clifford and Non-Clifford operations. For an individual node the storage scales at most linear in the number of nodes and linear in the nesting depth of the circuits. 

The paper is organized as follows. First, we review some background information concerning MBQC, stabilizer states, graph states and the Clifford group. Next, we present our protocol for distributing arbitrary quantum states in a quantum network. After presenting the protocol we discuss applications of the scheme to DQC before concluding our work.

\paragraph{Background.---} Measurement-based quantum computation is an alternative approach for executing quantum circuits \cite{BriegelMeas,BriegelMeas2, Gottesman1999}. Instead of passing a quantum state through gates, MBQC performs quantum operations via measurements on entangled quantum states. To that end one either prepares a state universal for computing, such as a 2D cluster state \cite{BriegelCluster}, or specialized states, referred to as resource states, executing only a particular quantum operation \cite{ZwergerQC,RausMeasQCcluster,Pirker2017}. Using resource states have been proven beneficial when it comes to storage, as those states are much smaller than 2D cluster states. To compute such a resource state, one uses the Jamiolkowski isomorphism \cite{Jamiolkowski}. This isomorphism enables one to identify a quantum state with each quantum operation. One can compute this state explicitly by preparing copies of Bell-states and applying the quantum operation to one half of the Bell-states. The resulting state executes the desired quantum operation probabilistically in terms of Bell-measurements on the other half of the Bell-states.

We also require stabilizer states and graph states for this work. We call a state $\ket{\psi}$ a stabilizer state if it is stabilized by elements from the Pauli group \cite{Nielsen}. Graph states correspond to specific stabilizer states. In particular a state $\ket{G}$ corresponding to the graph $G=(V,E)$ is referred to as graph state if its stabilizers correspond to the operators $X_{a} Z_{N(a)}$ for all $a \in V$ where $N(a)$ denotes the neighbors of $a$ originating from the edges in $E$. 

The Clifford group forms an important set of quantum operations in quantum computing. It comprises all quantum operations which map Pauli operators to Pauli operators under conjugation. They serve a special role in quantum computing for several reasons: First, it was proven that stabilizer states are local-Clifford equivalent to graph states \cite{VanDenNest2004}. Second, for operations from the Clifford group, the resource state to execute an entire circuit comprising only Clifford operations for MBQC is pure, a stabilizer state \cite{Backens_2014,KissingerVanDeWetering2025}, and minimal in size \cite{Zwerger2014} (i.e. consists only of input and output qubits). Third, for Clifford operations the execution in terms of MBQC via resource states is deterministic. Combining these results implies that the resource state of any Clifford operation mapping $i$ to $o$ qubits is local-Clifford (LC) equivalent to a graph state of size $i+o$, and the execution is deterministic. Ref. \cite{Kaldenbach_2025} uses similar results for performing MBQC with specific kinds of interleaved rotations in a non-network setting.

\paragraph{Protocol.---}

The protocol to distribute an arbitrary quantum state in a quantum network works as follows: We start with a quantum network comprising $n$ nodes. The goal is to distribute an arbitrary quantum state $\rho^{(m)}$ shared between $m \leq n$ nodes of network. First, the control-plane of the network performs the following steps (circuit-identification phase):

\begin{enumerate}
    \item Find a quantum circuit $\mathcal{C}$ which prepares the state $\rho^{(m)}$ using the all-zero state $\ket{0}^{\otimes n}$ as input via $\mathcal{C}$, i.e. find $\mathcal{C}$ such that $\rho^{(m)} = \mathcal{C}\left(\ket{0}^{\otimes n}\right)$ holds.
    \item Decompose the circuit $\mathcal{C}$ into sub-circuits $\mathcal{C}^{\textrm{cliff}}_{i}$ comprising only Clifford operations and Non-Clifford operations $\mathcal{C}^{\textrm{non-cliff}}_{i}$. The entire circuit consequently reads as 
    \begin{equation}\label{eq:decomposition}
     \mathcal{C} =  \prod^{d}_{i} \mathcal{C}^{\textrm{non-cliff}}_{i} \circ \mathcal{C}^{\textrm{cliff}}_{i}  
    \end{equation}
    where we assumed w.l.o.g. that the circuit starts with a Clifford part. We refer to the nesting depth $d$ also as Clifford-depth.
    \item For each $\mathcal{C}^{\textrm{cliff}}_{i}$ find its Jamiolkowski state $\ket{\psi^{\textrm{cliff}}_{i}}$, which executes the entire circuit $\mathcal{C}^{\textrm{cliff}}_{i}$ in a measurement-based way through in-coupling Bell-state measurements. We note that this state executes the entire circuit $\mathcal{C}^{\textrm{cliff}}_{i}$, not only a single operation thereof, using a minimal amount of qubits (that is, only input and output qubits). 
    \item For each $\mathcal{C}^{\textrm{non-cliff}}_{i}$ we assume, w.l.o.g., that it corresponds to a single two-qubit Non-Clifford gate for demonstration purposes. Any other gate sequence involving more qubits can be reduced to this case by decomposing $\mathcal{C}^{\textrm{non-cliff}}_{i}$ into a sequence of single and two-qubit gates. We use the result of \cite{Vidal2004} to find that a two-qubit Non-Clifford gate can be composed into a sequence of at most three CNOT gates, interleaved with single qubit rotations. As we are interested in a networked operation, we treat single qubit unitaries as free operations, as they don't require entanglement. We represent the CNOT gates of the sub-circuit $\mathcal{C}^{\textrm{non-cliff}}_{i}$ by the entangled state $\ket{\psi^{\textrm{non-cliff}}_{i}} = \ket{\psi^{\textrm{CNOT}}}^{\otimes 3}$ where $\ket{\psi^{\textrm{CNOT}}}$ corresponds to the resource state of a CNOT gate. 
\end{enumerate}

The output of this first phase corresponds to two sets of entangled states, namely the states $\ket{\psi^{\textrm{cliff}}_{i}}$ and $\ket{\psi^{\textrm{non-cliff}}_{i}}$ for $1 \leq i \leq d$ together with some single qubit unitaries between the CNOT states of $\ket{\psi^{\textrm{non-cliff}}_{i}}$. We note that the states are specific for the circuit $\mathcal{C}$. 


From this decomposition result we infer a state preparation protocol for entanglement-based quantum networks: The goal is to identify a network state such that the nodes can execute the circuit $\mathcal{C}$ via MBQC. That is, to prepare the state $\rho^{(m)}$ the $n$ nodes of the network prepare each the $\ket{0}$ state and execute the circuit $\mathcal{C}$ via MBQC by transforming the network state into the resource states $\ket{\psi^{\textrm{cliff}}_{i}}$ and $\ket{\psi^{\textrm{non-cliff}}_{i}}$ for $1 \leq i \leq d$. For each $i$, the $n$ nodes perform Bell-state measurements between the input state of the sub-circuit and the state $\ket{\psi^{\textrm{cliff}}_{i}}$ or $\ket{\psi^{\textrm{non-cliff}}_{i}}$. For $\ket{\psi^{\textrm{non-cliff}}_{i}}$ we note that the process may involve single qubit unitaries (via gates) and at most 3 CNOTs executed via the CNOT resource state $\ket{\psi^{\textrm{CNOT}}}$. After each MBQC step the nodes determine the correction operations due to the outcomes of the in-coupling Bell-state measurements and they apply these corrections before the next sub-circuit. Performing this for all $i$ prepares the state $\rho^{(m)}$. 

To identify a network state for this state preparation protocol, i.e. a state which can run the circuit $\mathcal{C}$, we recall that the states $\ket{\psi^{\textrm{cliff}}_{i}}$ correspond to pure stabilizer states, and that the MBQC implementation is deterministic. More importantly, we also recall that the state is minimal in terms of size and comprises only input and output qubits. That is, if the Clifford operation $\mathcal{C}^{\textrm{cliff}}_{i}$ maps $n$ to $n$ qubits it consists of $2n$ qubits. This state is LC equivalent to a graph state \cite{VanDenNest2004}. By using the results of \cite{Pirker_2018}
 we find that any $2n$ qubit graph state can be prepared by just using GHZ states of decreasing size, namely the states $\bigotimes^{2n}_{i=2} \ket{\textrm{GHZ}_{i}}$. For the Non-Clifford parts, assuming that any $\mathcal{C}^{\textrm{non-cliff}}_{i}$ comprises a single Non-Clifford two-qubit unitary, the network nodes require the state $\ket{\psi^{\textrm{CNOT}}}^{\otimes 3}$. Because the CNOT gate is a Clifford operation, the state $\ket{\psi^{\textrm{CNOT}}}$ is a pure stabilizer state, minimal in size and LC equivalent to a four qubit linear cluster state \cite{Vallone2008}. Therefore, one can prepare this state by having two Bell-states $\ket{\phi^{+}}$ and applying a CZ-gate to one side of the Bell-state. Hence, the nodes require six Bell-states to implement $\mathcal{C}^{\textrm{non-cliff}}_{i}$ (3 CNOT gates, two Bell-states for each) for any pair of nodes. The pair of nodes executing $\mathcal{C}^{\textrm{non-cliff}}_{i}$ depends on the circuit $\mathcal{C}$ and is not known apriori to a request. In total there are $n(n-1)/2$ pairs of nodes. As a result we propose the state indicated in Eq. (\ref{eq:networkstate}) as network state. 
 \begin{equation} \label{eq:networkstate}
 \left(\bigotimes^{2n}_{i=2} \ket{\textrm{GHZ}_{i}}\right)^{\otimes d} \left(\ket{\phi^{+}} \right)^{\otimes 3n(n-1)d} 
 \end{equation}
 The parameter $d$ arises from the nesting depth. We note that the $\ket{\phi^{+}}^{\otimes 3n(n-1)d}$ state allows to implement $d$ times, pair-wise, 3 CNOT gates between \emph{any} two nodes in the network for implementing a sub-circuit $\mathcal{C}^{\textrm{non-cliff}}_{i}$. If less gates are necessary, the number of these Bell-states can be reduced. 
 
\begin{figure*}[t]
    \centering
    \includegraphics[clip, width=0.8\textwidth]{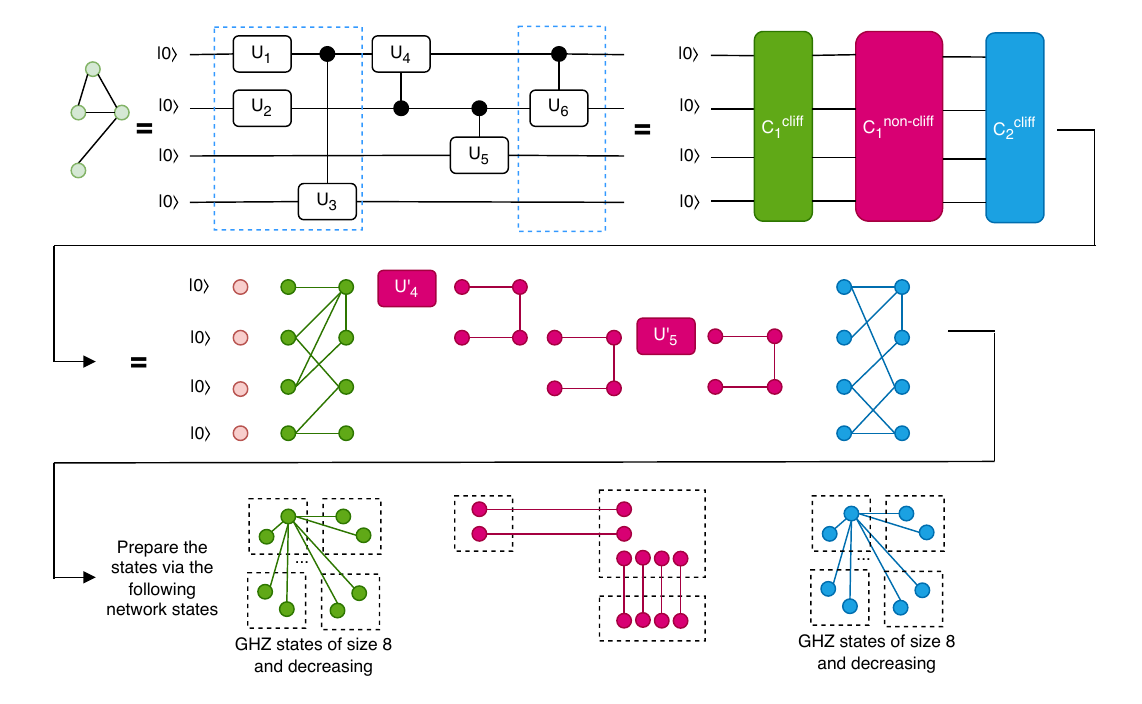}
    \caption{The figure summarizes the protocol. First, the preparation of $\rho^{(m)}$ is translated into a circuit, acting on the all zero input state. Next, the scheme partitions the circuit into Clifford and Non-Clifford parts, which we consequently represent either in terms of resource states of minimal sizes (green and blue states) or as a sequence of at most 3 CNOT resource state (pink) with interleaved single qubit unitaries. This gives ultimately rise to the network state of Eq. (\ref{eq:networkstate}), namely collections of GHZ states of decreasing sizes and Bell-states.}
    \label{fig:scheme}
\end{figure*}

 We find that if the nodes in the network share the state of Eq. (\ref{eq:networkstate}), they can prepare the state $\rho^{(m)}$ via $\mathcal{C}$ in terms of MBQC. Importantly, we point out that the nodes of the network can prepare any quantum state $\rho^{(m)}$ via a circuit of Clifford-depth $d$ by consuming the network state of Eq. (\ref{eq:networkstate}). The Clifford-depth $d$ is a tuneable parameter, and by increasing it the network can prepare more states. All states in our scheme correspond to two-colorable graph states, specifically either GHZ states or Bell-states. For these kind of states exist entanglement purification protocols \cite{Aschauer2005}, and hence it is straightforward for the network to preserve these states in terms of purification. Our scheme also allows for parallelization: If two disjoint subset of notes prepare states the nodes consume also only their respective parts of the network state of Eq. (\ref{eq:networkstate}). Fig. \ref{fig:scheme} summarizes the state preparation protocol and necessary network states.

 We derive the number of qubits the network needs to store as follows: For the state $\bigotimes^{2n}_{i=2} \ket{\textrm{GHZ}_{i}}$ the nodes store $2n(2n-1)/2 - 1$, see also the derivation in \cite{Pirker_2018} for the device level GHZ states. The Non-Clifford parts contribute solely with Bell-states, and as a consequence, the proposed scheme requires in total
 \begin{equation}\label{eq:scaling}
\left(n(2n-1) - 1\right)d + 6n(n-1)d
 \end{equation}
qubits. The first term corresponds to the contribution of GHZ states whereas the second term emerges from 3 CNOT states (6 Bell-states) for each $n(n-1)/2$ pair of nodes. To identify the necessary storage at a single node, we observe the following: To store the state $\bigotimes^{2n}_{i=2} \ket{\textrm{GHZ}_{i}}$, the last node must be able to store $2n-1$ qubits, as this is the number of total GHZ states assigning a leaf node to it. As a consequence the last node must be able to store 
 \begin{equation}\label{eq:scaling:node}
(2n-1)d + 2\cdot3(n-1)d = (8n-7)d
 \end{equation}
 qubits since every node has $n-1$ pairings with other nodes, two Bell-states for one CNOT, three CNOT gates for a Non-Clifford two qubit gate and a total of $d$ copies thereof.
 
Optimization with regards to the size of GHZ states can be done: Instead of distributing large GHZ states $\ket{\textrm{GHZ}_{i}}$ in Eq. (\ref{eq:networkstate}) we decompose the state $\ket{\textrm{GHZ}_{i}}$ into the states $\ket{\textrm{GHZ}_{3}}$ and merge them at their root node into the state $\ket{\textrm{GHZ}_{i}}$. We note though that this will increase the storage scaling as presented in Eq. (\ref{eq:scaling}).

\paragraph{\label{sec:dqc}Applications.---}

The results have a direct impact on distributed quantum computing: Suppose the nodes of the network correspond to QPUs. The presented scheme provides a recipe to prepare a state $\rho^{(m)}$ by executing the circuit the $\mathcal{C}$ in a distributed way. For that purpose the networks goal is to find a circuit $\mathcal{C}$ such that $\rho^{(m)} = \mathcal{C}\left(\ket{0}^{\otimes n}\right)$, and consequently decompose the circuit $\mathcal{C}$ into Clifford and Non-Clifford parts. However the scheme also works the other way around: Suppose the network nodes share the state of Eq. (\ref{eq:networkstate}). Then, the network can implement any quantum circuit $\mathcal{C}$ which admits a decomposition of Eq. (\ref{eq:decomposition}), i.e. which corresponds to a nesting of Clifford and Non-Clifford sub-circuits of level $d$ at most. That is, the quantum network refers to a network of nodes carrying out distributed quantum computing of all circuits that can be described by Eq. (\ref{eq:decomposition}) in terms of MBQC. We note that the Clifford parts of the circuit are heavily compressed due to the use of Jamiolkowski-states, as the resource states are minimal in size. Importantly, we find that the storage requirements of the whole network scale \emph{linear} in terms of the circuit depth $d$ and only \emph{quadratically} in terms of number of nodes. 

We point out that the scheme itself does not impose any restrictions on how to partition nodes in the network: The protocol as presented assumes that one node corresponds to one wire in the circuit $\mathcal{C}$. This corresponds to a minimal assumption, and for DQC several nodes can be grouped together into more powerful nodes without altering the protocol or required entangled states. 

\paragraph{Summary.---} We presented a scheme for entanglement-based quantum networks to go beyond the preparation of graph states. The scheme combines results from measurement-based quantum computing, stabilizer states, graph states and entanglement-based quantum networks. Instead of directly preparing a requested state via unitaries and measurements the protocol translates a preparation request into a circuit execution via MBQC. Our protocol is deterministic and the network state for the protocol comprises Bell-states and GHZ states. For both of these states exist entanglement purification protocols, enabling their efficient preparation. The protocol's required storage scales linearly in terms of network size and supported nesting depth $d$, and has important applications to distributed quantum computing.
As an outlook it would be interesting to investigate other kinds of states as network states achieving the same functionality. This could lead to reduced storage requirements. Furthermore, grouping together multiple network nodes of our scheme into a single node could also give rise to more efficient schemes for DQC. 

\paragraph{Acknowledgements.---}

This research was funded in whole or in part by the Austrian Science Fund (FWF) 10.55776/P36009, 10.55776/P36010, 10.55776/PAT1710825 and 10.55776/COE1. For open access purposes, the author has applied a CC BY public copyright license to any author accepted manuscript version arising from this submission. Finanziert von der Europ\"aischen Union - NextGenerationEU. 

\bibliography{bibliography}
\bibliographystyle{ieeetr}

\clearpage

\end{document}